# NATURE-3B

# Nature Protecting Benchmarks

Nature-3B

Benchmarks • Bonds • Banks

Funded by
the European Union

| | |
| --- | --- |
| **Author** | **Theodor Cojoianu (AG), (tcojoianu@smu.edu.sg)<br>Andreas Hoepner (UCD) (andreas.hoepner@ucd.ie),<br>Fabiola Schneider (UCD) (fabiola.schneider@ucd.ie),<br>Gabija Zdanceviciute (UCD) (gabija.zdanceviciute@ucd.ie)** |
| **Project Title** | NATURE-3B: Including Nature in Decision Making of Central Banks, Investment Benchmarks & Bond Issuers |
| **Project Number** | 101182455 |
| **Call** | HORIZON-CL6-2024-BIODIV-01 |
| **Topic** | HORIZON-CL6-2024-BIODIV-01-4 |
| **Project Start Date** | 1st January 2025 |
| **Duration** | 36 months |
| **Abstract** | Building on the established framework of EU Climate Benchmarks, this report proposes minimum standards for three voluntary nature benchmarks: the Nature Impact Transition Benchmark (NITB), the Nature Protection Benchmark (NPB) and the Sustainable Nature Protection Benchmark (SNPB). The framework establishes measurable targets and progressive reduction pathways to eliminate portfolio exposure to economic activities with insufficiently mitigated negative impacts on biodiversity by 2050. The proposed benchmarks aim to facilitate capital mobilisation at scale, enhance transparency across nature-related investment strategies, manage biodiversity-related financial risks and incentivise companies to mitigate their adverse impacts on nature. |
| **Keywords** | Nature Protection Benchmarks; Sustainable Investment benchmarks; Self-improving benchmarks; Sustainable finance regulation; Biodiversity risk; Nature risk; Environmental risk; PAB; CTB. |

# Acknowledgments & Disclaimer

This work was funded by the European Union’s Horizon Europe programme through the Nature-3B project (Grant Agreement No. 101182455; https://doi.org/10.3030/101182455 ).

Views and opinions expressed are, however, those of the author(s) only and do not necessarily reflect those of the European Union or the European Research Executive Agency (REA). Neither the European Union nor the granting authority can be held responsible.

# Table of Contents

## List of Tables

## List of Figures

# Executive Summary

In this report we propose a set of voluntary nature benchmarks that expand the existing sustainable finance toolset with regards to the environmental objectives, relying on the established financial tool of self-improving benchmarks. The proposed EU Nature Benchmarks are aimed at supporting the protection and restoration of biodiversity and ecosystems objective of the EU which is also one of the six environmental objectives of the Taxonomy Regulation. Innovation in this domain is imperative for effectively channelling capital towards sustainable investments and realising our goals in mobilising financial resources for financing the transition to a sustainable future for all.

While climate benchmarks enjoy great popularity - as evident in Climate Benchmarks (EU Paris-Aligned and Climate Transition benchmarks), which grew to €180bn in assets under management in just over three years[1] - flows into biodiversity focused funds is less than €1bn in assets under management as of 2023 by one estimation[2].

The gap between climate and nature benchmarks is mirrored in the academic evidence on how financial markets price nature. The leading equity study finds no unconditional biodiversity-footprint premium over 2019–2022; a premium emerges only after the Kunming Declaration (October 2021) and the launch of the Taskforce on Nature-related Financial Disclosures (TNFD), when high-footprint firms experienced sharp relative price declines (Garel et al., 2024). Markets also penalise direct, attributable operational impacts far more consistently than the value-chain impacts that account for most ecological harm (Duan et al., 2026). Nature-related pricing is therefore state-dependent and triggered by policy and standard-setting signals. A labelled EU Nature Benchmark is precisely such a signal: it supplies the attribution, comparability and time-bound trajectory that investors currently lack, and it does so through the same self-improving mechanism that made the EU Climate Benchmarks successful.

The main objectives of the proposed benchmarks are to (a) show how benchmarks can incentivise companies to mitigate adverse impacts to biodiversity meaningfully while leaving benchmarks’ administrators with an important level of flexibility in designing their methodology; (b) provide investors with an appropriate tool to align nature objectives with their investment strategy; (c) increase transparency on investors’ exposure to adverse impacts on biodiversity. Ultimately, we aim to support the development of innovative tools that contribute to a sustainable future for all.

This brief proposes minimum standards for three nature benchmarks:

I. the Nature Impact Transition Benchmark (NITB),

[1] https://finance.ec.europa.eu/publications/platform-sustainable-finance-report-investing-transition-benchmarks_en

[2] https://www.msci.com/research-and-insights/blog-post/biodiversity-funds-brwelcome-to-the-jungle

II. the Nature Protection Benchmark (NPB),

III. and the Sustainable Nature Protection Benchmark (SNPB).

**Users.** The main users of Nature Benchmarks are institutional investors such as pension funds, foundations and (re)insurance companies with the objective of protecting a significant share of their assets against various investment risks related to the loss of biodiversity and ecosystems.

**Relevance across asset classes.** Although the minimum standards below are formulated for equity indices, the evidence that nature-related risk is priced is at least as strong in credit as in equities. Acute biodiversity events widen corporate-bond spreads in high-impact sectors (Cherief et al., 2022; Soylemezgil & Uzmanoglu, 2024), borrowers with higher biodiversity risk pay syndicated-loan spreads approximately 32 basis points higher (Bax & Ćehajić, 2026), and textual measures of biodiversity transition risk are associated with shorter distance-to-default (Vu & Vo, 2025). For (re)insurers and pension funds whose balance sheets are dominated by fixed income, the benchmark methodology is therefore expected to be applied by administrators to corporate-bond universes as well.

**Definition and use cases.** A nature benchmark is defined as an investment benchmark that incorporates – next to financial investment objectives - specific objectives related to minimising and ultimately eliminating investment exposure to economic activities which negatively affect biodiversity-sensitive areas through the selection and weighting of underlying constituents.

A nature benchmark can serve as:

- Underlying for passive investment strategies
- An investment performance benchmark for nature-related strategies
- An engagement tool
- A policy benchmark to help guide strategic asset allocation (SAA)

While benchmarks incorporating constraints or objectives related to sustainability have primarily been built around climate risk reduction objectives, the Nature Benchmarks proposed in this brief have broader ambitions. Investors using these new types of benchmarks not only intend to hedge against environmental risks but also have the ambition to direct their investments towards opportunities related to creating a sustainable future for all.

**Differentiation.** The three types of nature benchmarks are pursuing a similar objective but differ in terms of their ambition.

**Table 1: Summary of minimum standards of the proposed EU Nature Protection and Nature Impact Transition Benchmarks**

| Minimum standards | Nature Impact Transition Benchmark<br>NITB | Nature Protection Benchmark<br>NPB | Sustainable Nature Protection Benchmark<br>SNPB |
| --- | --- | --- | --- |
| **Key Metric** | Share of investments in investee companies with sites/operations located in or near to biodiversity -sensitive areas where activities of those investee companies negatively affect those areas without sufficient mitigation in place [closely aligned to key SFDR PAI] | Share of investments in investee companies negatively affect biodiversity either directly or through their upstream or downstream value chain without sufficient mitigation in place. [More advanced yet consistent with key SFDR PAI] | Share of investments in investee companies negatively affect biodiversity either directly or through their upstream or downstream value chain without sufficient mitigation in place. [More advanced yet consistent with key SFDR PAI] |
| **Initial exposure reduction relative to parent index (baseline year 2024)** | 0% | 30% | |
| **Year-on-year self-improvement compared to parent index** | 10% | | |
| **Universe Pre-Filters** | CTB Exclusions & UNGP+<br>(a) companies involved in any activities related to controversial weapons<br>(b) companies involved in the cultivation and production of tobacco<br>(c) companies that benchmark administrators find in violation of the UNGC principles or the OECD Guidelines for MNE; or the UNGP+ | CTB Exclusions & UNGP+<br>(a) companies involved in any activities related to controversial weapons<br>(b) companies involved in the cultivation and production of tobacco<br>(c) companies that benchmark administrators find in violation of the UNGC principles or the OECD Guidelines for MNE; or the UNGP+ | CTB Exclusions & UNGP+<br>(a) companies involved in any activities related to controversial weapons<br>(b) companies involved in the cultivation and production of tobacco<br>(c) companies that benchmark administrators find in violation of the UNGC principles or the OECD Guidelines for MNE; or the UNGP+ |
| **Activity Exclusions (immediate)** | | PAB Exclusions<br>d) companies that derive 1% or more of their revenues from exploration, mining, | PAB Exclusions<br>d) companies that derive 1% or more of their revenues from exploration, mining, |
| | | extraction, distribution or refining of hard coal and lignite<br><br>e) companies that derive 10% or more of their revenues from the exploration, extraction, distribution or refining of oil fuels<br><br>f) companies that derive 50 % or more of their revenues from the exploration, extraction, manufacturing or distribution of gaseous fuels | extraction, distribution or refining of hard coal and lignite<br><br>e) companies that derive 10% or more of their revenues from the exploration, extraction, distribution or refining of oil fuels<br><br>f) companies that derive 50 % or more of their revenues from the exploration, extraction, manufacturing or distribution of gaseous fuels<br><br>g) companies that derive 50 % or more of their revenues from electricity generation with a GHG intensity of more than 100 g $CO_2$ e/kWh |
| **Activity Exclusions (from 2035)** | | Companies with new capex for greenfield activities which directly convert natural habitats in biodiverse sensitive areas.<br><br>Companies who do not have a deforestation policy or do not declare themselves deforestation free. | Companies with new capex for greenfield activities which directly convert habitats in biodiverse sensitive areas.<br><br>Companies who do not have a deforestation policy or do not declare themselves deforestation free |
| **Exposure constraints** | Minimum exposure to companies which negatively affect biodiversity-sensitive areas (with or without sufficient mitigation) at benchmark launch is at least equal to the exposure in the parent index. | | |
| ***Relevance oriented minimum standards*** | | | |
| **Disqualification from label if 2 consecutive years of misalignments with trajectory** | Immediate | | |

| | |
| --- | --- |
| **Review Frequency** | Minimum requirements shall be reviewed every three years to recognise market development as well as technological and methodological progress. |

The minimum standards for Nature Protection Benchmarks build on the framework of EU Climate Benchmarks regulation (*Regulation (EU) 2020/1818*) to achieve the overarching objective of minimising and ultimately eliminating investment exposure to economic activities, which negatively affect biodiversity-sensitive areas without sufficient mitigation, through the selection and weighting of underlying constituents.

The differing minimum standards across the three proposed Nature Protection Benchmarks result in distinct levels of ambition and nature-related exposure profiles, allowing investors to select the approach that best reflects their investment objectives.

**Nature Impact Transition Benchmark (NITB).** Intended for investors seeking a transition-oriented approach that progressively reduces exposure to companies with unmitigated negative impacts on protected areas only, while maintaining the broadest investable universe. It provides an entry point for investors seeking to improve the nature risk exposure.

**Nature Protection Benchmark (NPB).** Intended for investors seeking stronger protection against unmitigated nature impacts, spanning beyond nature protected areas. It provides a more immediate and broader adjustment of portfolio exposure than the NITB, while introducing additional safeguards against activities that are inconsistent with the benchmark’s protection objective.

**Sustainable Nature Protection Benchmark (SNPB).** Intended for investors seeking the highest level of protection against unmitigated nature impacts. It combines the NPB’s stronger protection against negative nature impacts with more comprehensive fossil fuel-related safeguards. These exclusions allow for full alignment with the ESMA Fund Naming Guidelines (ESMA, 2024), providing the most restrictive approach for investors seeking to address nature and climate considerations together.

# 1 Introduction

The loss of biodiversity and degradation of ecosystems require substantial financial resources and a shift in how capital is allocated. Yet nature remains weakly integrated into mainstream investment strategies: biodiversity-focused funds held less than €1 billion in assets under management as of 2023 (Mahmood and Guo, 2023), while investors lack a common, scalable framework for incorporating nature-protection objectives into portfolio construction. This contrasts with climate, where standardised benchmark-based tools have become an established part of the sustainable finance toolset.

The EU Climate Benchmarks provide an established framework for doing this. The voluntary EU Climate Transition Benchmark (CTB) and EU Paris-aligned Benchmark (PAB) translate climate objectives into minimum requirements for benchmark construction, formulated around a set of strategic exclusions and a year-on-year self-improvement trajectory. Since their introduction into EU regulation in 2020, the Climate Benchmark market has grown to approximately €180 billion in assets under management by December 2024 (Platform on Sustainable Finance, 2024), demonstrating the potential for a common benchmark framework to support rapid market adoption.

Nature benchmarks can build on this architecture, although the key metric question poses a challenge. Unlike climate, where greenhouse gas emissions provide an established and quantifiable metric, impacts on biodiversity and ecosystems are multidimensional and location-specific. The Nature Protecting Benchmarks proposed in this brief therefore focus on progressively reducing investment exposure to economic activities that negatively affect biodiversity-sensitive areas without sufficient mitigation. As with the EU Climate Benchmarks, the proposed framework allows investors to tailor benchmark construction to their preferred design choices beyond the minimum standards, including by adding requirements that increase exposure to activities contributing positively to the protection and restoration of biodiversity and ecosystems.

This brief proposes minimum standards for three voluntary benchmarks—the Nature Impact Transition Benchmark (NITB), Nature Protection Benchmark (NPB) and Sustainable Nature Protection Benchmark (SNPB)—and provides the rationale for their key design choices. The proposals adapt the self-improving approach of the EU Climate Benchmarks to nature, informed by the availability of nature-related data and disclosures and emerging empirical evidence from financial markets.

# 2 Objectives & Theory of Change

## 2.1 Biodiversity and Ecosystems Objectives

The EU Biodiversity Strategy for 2030 sets forth the EU's commitment to advancing the goals of the Convention on Biological Diversity. It aims to lead the global effort to halt biodiversity decline, showcasing leadership through actions and striving for a transformative global biodiversity agenda at the CBD's 15th Conference of the Parties. The strategy envisions that by 2050, ecosystems worldwide will be restored, resilient, and properly safeguarded. It advocates for adopting the principle of biodiversity net gain, which means enhancing nature beyond what is used. The strategy also calls for a global commitment to prevent any species from becoming extinct due to human activities.

The 2030 roadmap of the EU details an essential goal: to set Europe's biodiversity on a recovery trajectory by 2030, which will benefit people, the planet, the climate, and the economy. This goal aligns with the Sustainable Development Goals for 2030 and the Paris Agreement's objectives. The ultimate aim is to halt any further declines in the conservation status of all protected areas and species by 2030, and to improve or significantly enhance the condition of at least 30% of species and habitats that are currently not in a satisfactory state.

Thus, a key imperative emerges: that all significant pressure on biodiversity-sensitive areas are stopped to a significant extent by 2030 and completely by 2050, to allow for nature regeneration.

Given this overarching objective, **a nature benchmark is defined as an investment benchmark that incorporates – next to financial investment objectives - specific objectives related to minimising and ultimately eliminating investment exposure to economic activities which negatively affect biodiversity-sensitive areas through the selection and weighting of underlying constituents**.

Achieving these objectives requires identifying economic activities that negatively affect biodiversity, assessing their effects, and distinguishing effective mitigation from impacts that remain unaddressed. Where sufficiently robust data exist, these distinctions can be translated into benchmark rules through the selection and weighting of constituents.

This extends the sustainable finance toolkit to nature. By adjusting investment exposure according to activities’ effects on biodiversity-sensitive areas and the adequacy of mitigation, nature benchmarks can help investors align portfolios with biodiversity protection and restoration. Their use may also strengthen incentives for companies to mitigate adverse impacts by differentiating between mitigated and unmitigated effects.

## 2.2 Evidence from Financial Markets: Why a Nature Benchmark Is Needed Now

The theory of change set out above rests on the premise that a benchmark can redirect capital away from economic activities which negatively affect biodiversity-sensitive areas. The empirical literature on the pricing of nature in financial markets provides both support for this premise and guidance on how the benchmark should be designed. Its central conclusion is one of partial internalisation: markets discipline some forms of nature damage — those that are visible, attributable to a named issuer and connected to a plausible financial consequence — while ignoring diffuse supply-chain impacts, unobserved ecosystem dependencies and many future public costs.

The empirical evidence further suggests that policy and information signals can strengthen the financial relevance of nature-related impacts, while also informing how policy and benchmark rules should be designed to improve systemic incorporation of those impacts. Table 2 summarises the main findings and their implications for the nature benchmark design choices made in this report.

**Pricing is state-dependent and triggered by policy signals.** Using a corporate biodiversity footprint for 2,106 listed firms in 34 countries, Garel et al. (2024) find that the footprint does not explain the cross-section of stock returns over 2019–2022 as a whole. A significant premium emerges only after the Kunming Declaration of October 2021, when a one-standard-deviation increase in the footprint is associated with approximately 18.5 basis points of additional monthly return (about 2.2% annualised). In the three days after the Declaration, high-footprint stocks underperformed low-footprint stocks by approximately 1.14%, and a similar relative decline of roughly 1.5% followed the launch of the TNFD in June 2021. The premium is stronger in countries with weaker biodiversity protection and survives controls for carbon emissions and climate regulatory exposure. The market reaction is not a response to observed species loss; it is a repricing of the probability that regulation, litigation, disclosure or investor scrutiny will change future cash flows. This is the mechanism through which the EU Nature Benchmarks are expected to operate: a labelled, self-improving benchmark converts the EU's 2030 and 2050 biodiversity commitments into a credible, dated expectation that exposure to unmitigated impacts will be progressively withdrawn.

**Markets price direct impacts but not value-chain impacts.** Duan et al. (2026), using 2,070 firms in 39 countries, separate direct operational impacts from indirect value-chain impacts and find a pricing penalty in the implied cost of equity for the former only. Indirect ecological footprints are largely ignored by investors, because they are harder to observe and responsibility for them is distributed across buyers, suppliers, logistics providers, consumers and governments. This finding is the empirical justification for the differentiation between the two families of benchmarks proposed here. The Nature Impact Transition Benchmark is anchored on direct, site-level impacts (the SFDR PAI), which markets already partially price and for which disclosure is most advanced. The Nature Protection Benchmarks deliberately extend the key metric to upstream and downstream value-chain impacts, i.e. to the exposure that markets currently fail to internalise, and which therefore offers the largest scope for additional impact.

**Credit markets adjust price before quantity.** Bax & Ćehajić (2026) match 7,670 syndicated loans to 718 US borrowers and find that higher biodiversity risk raises loan spreads by approximately 32 basis points (around 18% of the sample mean), while effects on loan volumes are generally weak and insignificant. Following an environmental violation, the sensitivity of loan pricing to biodiversity risk increases by approximately 51 basis points, and pricing is stronger among banks committed to sustainability principles. In corporate bonds, acute biodiversity events widen spreads for issuers in high-impact sectors such as paper products, steel, chemicals, oil and gas, transport infrastructure and utilities (Cherief et al., 2022). Two implications follow. First, financial markets currently charge for nature risk without restricting the quantity of capital allocated to it; a benchmark with a mandatory exposure-reduction trajectory supplies the missing quantity channel. Second, fines, regulatory interventions and environmental violations are validated by the lending evidence as credible signals of unmitigated impact, which supports their use as inputs for classifying companies under the Nature Protection Benchmarks.

**Controversies and news are price-relevant, with a lag.** Biodiversity-related reputational disasters are associated with stock-return and volatility responses that vary with the novelty and severity of the event (Akyıldırım & Corbet, 2025), and European media narratives about biodiversity are associated with lower stock prices, with effects peaking several months after the shock (Azqueta-Gavaldon et al., 2026). Information about biodiversity impacts therefore diffuses gradually rather than being absorbed instantaneously. This supports the proposal that concerns raised by non-conflicted third parties, including NGOs, constitute a valid source for classifying companies as negatively affecting biodiversity, and it is consistent with allowing a six-month period during which companies may evidence that the impact has been mitigated before their weight is reduced.

**Policy events produce heterogeneous rather than uniform effects.** An event study of MSCI Europe constituents around the approval of the EU Nature Restoration Law finds that firms with high prior biodiversity-incident scores show limited or positive abnormal returns, whereas firms previously viewed as low-risk experience null or negative effects (Capelli et al., 2025). Known high-risk firms had already been repriced, while newly recognised compliance costs fell on others. This cautions against a benchmark that relies on blanket exclusions: abrupt reallocation can produce uneven and poorly targeted repricing. The transition pathway proposed here — a 30% initial reduction for the Nature Protection Benchmarks and a 10% year-on-year self-improvement for all three benchmarks — allows orderly reallocation and rewards companies that credibly mitigate their impacts.

**Institutional investors are already reallocating, but without a common standard.** Physical and biodiversity risk negatively predict domestic and foreign institutional ownership, and institutions appear more likely to engage with high-dependency firms at home while divesting from similar firms abroad (Chaieb et al., 2024). Fund-level evidence shows that the Kunming Declaration led managers to reallocate away from countries with high biodiversity risk, with countries adopting stronger legal protection for nature partly shielded from this reallocation (Kaat & Raabe, 2026). These results show that capital is moving, but they leave open whether the flows reduce the cost of capital for companies that mitigate their impacts or merely shift exposure across jurisdictions. The key metric proposed here is anchored to sites and to the presence or absence of mitigation, not to country of domicile, precisely so that the benchmark rewards ecological outcomes rather than geographic rotation. The evidence on domestic engagement also underpins the use of the benchmarks as an engagement tool.

**Nature is distinct from climate, but the boundary is difficult to identify.** Land use, water pollution, greenhouse-gas emissions, deforestation and ecosystem degradation are interlinked, and biodiversity measures partly proxy climate and general environmental exposure. The equity premium identified by Garel et al. (2024) survives controls for carbon emissions and a footprint measure that removes the greenhouse-gas component, and the loan evidence of Bax & Ćehajić (2026) finds all four granular drivers (air pollution, climate change, land use, water pollution) priced, but no current measure fully isolates nature risk. This is why the Nature Protection Benchmarks retain the Paris-Aligned Benchmark activity exclusions while introducing a separate nature-specific key metric, and why the review process (Section 3.6) should test whether the benchmarks' nature exposure is additional to climate exposure rather than a restatement of it.

**Nature-positive instruments are not yet investable at scale.** The literature is clear that conservation bonds, biodiversity credits and nature-linked instruments are developing, but the evidence concerns contractual design and investor intentions rather than secondary-market price discovery or realised risk-adjusted returns. Only 33 of 158 biodiversity metrics in an IFC catalogue are used in bond issuance, and liquid markets favour simple, verifiable measures such as protected hectares or forest cover (Sayn-Wittgenstein et al., 2025). The voluntary non-compensatory biodiversity-credit market was estimated at only USD 2–8 million, and approximately 23% of pilot initiatives have unclear or undescribed counterfactuals (Wunder et al., 2025). Most European biodiversity projects lack sufficiently reliable private cash flows, and carbon credits remain more bankable than biodiversity outcomes (Zu Ermgassen et al., 2026). For a benchmark intended to underlie passive strategies at scale, this argues for minimising exposure to negative impacts using a simple and verifiable site-based metric, rather than for allocation towards nature-positive assets whose additionality and pricing remain unproven. Biodiversity offsets, which the CDP data show are already deployed at over c. 400 sites, should accordingly be treated as the last step of the mitigation hierarchy rather than as evidence of net positive impact.

| Market | Key empirical finding | Representative evidence | Implication for EU Nature Benchmarks |
| --- | --- | --- | --- |
| **Public equities** | No unconditional biodiversity-footprint premium over 2019–2022; a premium of c. 2.2% annualised and relative price declines of c. 1.1–1.5% for high-footprint firms appear only after the Kunming Declaration and the TNFD launch. Direct operational impacts are penalised in the implied cost of equity; Scope 3 (value-chain) impacts are largely ignored. | Garel et al. (2024); Duan et al. (2026) | Policy and standard-setting signals make nature risk price-relevant: an EU label is such a signal. The two-tier design (NITB anchored on direct site-level impacts; NPB extending to the value chain) targets the exposure that markets currently fail to price. |
| **Corporate bonds** | Acute biodiversity events widen option-adjusted spreads for issuers in high-impact sectors (paper, steel, chemicals, oil and gas, transport infrastructure, utilities); a biodiversity factor | Cherief et al. (2022); Soylemezgil & Uzmanoglu (2024) | Sector concentration of the price effect coincides with the sectors reporting the most sites in biodiversity-sensitive areas (Figure 2). Benchmarks are |
| | retains explanatory power after conventional credit factors. | | relevant for fixed-income allocations. |
| **Bank lending** | Higher biodiversity risk raises loan spreads (c. +32 bp, 18% of the sample mean) but has weak effects on loan volumes; pricing sensitivity increases by c. 51 bp after an environmental violation and is stronger among banks committed to sustainability principles. | Bax & Ćehajić (2026); Wu & Chao (2026) | Markets adjust price before quantity. A benchmark with a mandatory exposure-reduction trajectory supplies the missing quantity channel. Fines and regulatory interventions are validated as credible signals of unmitigated impact. |
| **Attention, news and controversies** | Biodiversity-related reputational disasters move stock returns and volatility; media narratives lower prices with effects peaking several months after the shock, consistent with gradual information diffusion. | Akyıldırım & Corbet (2025); Azqueta-Gavaldon et al. (2026) | Supports the use of controversies raised by non-conflicted third parties as a classification source, and a six-month window for companies to evidence mitigation. |
| **Policy events** | Abnormal returns around the approval of the EU Nature Restoration Law are heterogeneous: firms with high prior biodiversity-incident scores show limited or positive reactions, low-exposure firms null or negative ones. | Capelli et al. (2025) | Blanket exclusion would produce abrupt and uneven repricing. A transition pathway with annual self-improvement allows orderly reallocation and rewards credible mitigation. |
| **Institutional flows** | Physical and biodiversity risk reduce domestic and foreign institutional ownership; after the Kunming Declaration funds reallocated away from high-biodiversity-risk countries, less so where legal protection of nature is stronger. Institutions engage at home but divest abroad. | Chaieb et al. (2024); Kaat & Raabe (2026) | Investors are already reallocating without a common standard. Flows can merely shift geography; a site-level, mitigation-conditional metric anchors the benchmark to ecological outcomes and supports the engagement use case. |
| **Measurement and nature-positive instruments** | Only 33 of 158 catalogued biodiversity metrics are used in bond issuance; liquid markets favour simple, verifiable measures. The voluntary biodiversity-credit market is estimated at USD 2–8 million, with c. 23% of pilots lacking a clear counterfactual. | Sayn-Wittgenstein et al. (2025); Wunder et al. (2025); Ermgassen et al. (2025) | Justifies a simple, site-based key metric consistent with SFDR PAI 7, and a focus on minimising negative impact rather than on allocation to still-immature nature-positive assets. |

*Table 2: Summary of financial-market evidence on nature-related risk and implications for the design of the EU Nature Benchmarks*

# 3 Description of Nature Benchmarks

Table 1 outlines the minimum standards for the three proposed nature benchmarks:

I. Nature Impact Transition Benchmark (NITB),
II. Nature Protection Benchmark (NPB), and
III. Sustainable Nature Protection Benchmark (SNPB).

The three types of nature benchmarks pursue a common objective but differ in their level of ambition. Following the EU Climate Benchmark architecture, common minimum standards provide comparability while allowing benchmark administrators flexibility beyond these requirements.

The Nature Impact Transition Benchmark (NITB) provides a transition-oriented approach, progressively reducing exposure to companies with unmitigated negative impacts associated with *protected* sites or operations in or near biodiversity-sensitive areas. The Nature Protection Benchmark (NPB) increases ambition by extending the assessment to upstream and downstream value-chain impacts and expanding *beyond protected* sites. It further incorporates baseline exclusion criteria and therefore requires stronger adjustment in exposure from inception. The Sustainable Nature Protection Benchmark (SNPB) applies the same nature-related requirements as the NPB but requires a full set of EU PAB activity exclusions, delivering significantly reduced fossil-fuel exposures.

The minimum standards consist of five interrelated pillars:

1) Key metric - defines which negative biodiversity impacts drive benchmark construction. The NITB focuses on direct, site-level impacts in or near protected biodiversity-sensitive areas, closely aligned with the SFDR biodiversity PAI. The NPB and SNPB extend the metric to negative impacts arising directly and through upstream and downstream value chains and span beyond protected areas.
2) Key metric pathway - determines the required reduction in exposure to unmitigated negative impacts. All three benchmarks require a 10% year-on-year reduction in key metric exposure. The NPB and SNPB additionally require a 30% reduction relative to the parent index at inception. The pathway makes improvement progressive rather than static and provides measurable basis for demonstrating progress over time.

3) Key metric exposure constraint - ensures that reductions reflect mitigation, not just a shift in benchmark weights. Exposure to companies which negatively affect biodiversity-sensitive areas must remain at least equal to their exposure in the parent index. The benchmark therefore cannot meet its key metric pathway simply by reducing exposure to such companies; it must differentiate between companies according to whether their negative impacts are sufficiently mitigated. This creates an incentive for improvement while maintaining exposure to relevant economic activities.
4) Activity based exclusions - establish the boundaries of the eligible universe. Exclusions remove activities considered incompatible with the ambition of the respective benchmark and align with ESMA fund naming guidelines (ESMA, 2024).
5) Activity based exclusions from 2035 - establish forward-looking safeguards against activities inconsistent with the nature protection objective. Companies undertaking new capital expenditure on greenfield activities that directly convert natural habitats in biodiversity-sensitive areas, or companies without a deforestation policy or commitment to being deforestation-free, are excluded from 2035. The 2035 implementation date provides a transition period for companies to align future capital expenditure and deforestation policies with these requirements, while establishing a clear forward-looking threshold for continued benchmark eligibility.

The following sections detail each of the minimum standard pillars and outline recommendations for methodology review.

## 3.1 Key Metrics

Unlike the Climate Benchmarks, by design nature benchmarks face a challenge with defining the key metric for achieving biodiversity-related objectives. Given the difficulty to equate and aggregate nature-related impacts at the level of a corporate entity, we propose the main metric for the three types of nature benchmarks to be based on exposure to companies whose activities negatively affect biodiversity-sensitive areas **without sufficient mitigation**.

The key metric definition further differs for the three types of proposed benchmarks due to their differing level of ambition.

### 3.1.1 Key Metric – EU Nature Impact Transition Benchmark

Nature Impact Transition Benchmark (NITB) is proposed to be based on the SFDR Principle Adverse Impact indicator (PAI) to biodiversity as defined below.

$$\frac{\sum_{i=1}^{n}\left(\begin{array}{c}\textit{current value of investment}_i\textit{ in investee companies with sites or operations located in or near to}\\ \textit{biodiverisity sensitive areas where activities of those investee companies negatively affect those areas,}\\ \textit{without sufficient mitigation}\end{array}\right)}{\textit{current value of all investments}}$$

*where n is the number of investee companies in the investments*

In this context ‘biodiversity-sensitive areas’ means Natura 2000 network of protected areas, UNESCO World Heritage sites and Key Biodiversity Areas (‘KBAs’), as well as other protected areas, as referred to in Appendix D of Annex II to Commission Delegated Regulation (EU) 2021/2139.

### 3.1.2 Direct Impacts vs. Upstream/Downstream Impacts and Dependencies

The SFDR PAI definition captures very well economic activities which are directly having a negative impact on biodiverse sensitive areas. In order to further capture economic activities which are driving biodiversity loss indirectly as downstream demand drivers (e.g. any economic activity on the mid and downstream of EU Deforestation Law covered commodities), and to further extend the theory of change and a pathway to improve the state of biodiversity globally, we propose that Nature Protection Benchmarks minimises economic activities which negatively affect biodiversity sensitive areas both directly as well as through their upstream and downstream supply chains. Supply chains can themselves depend upstream on biodiversity (e.g. consumer staples sector dependence on pollination upstream) or simply depend on supply chains which negatively affect biodiversity without depending on it directly (e.g. manufacturing sourcing from new mining activities which convert natural habitats in protected areas). On the downstream supply chain impacts side, one example which can illustrate overall value chain impacts on biodiversity can be found in the fertiliser manufacturing industry. While fertiliser manufacturing does not necessarily directly affect biodiversity, the application of fertiliser can result in the loss of biodiversity.

Biodiversity and more broadly, nature related impacts cannot be easily benchmarked against one another, and hence the CO2-equivalent metric which embodies the impact of different economic activities on the climate does not apply in the same for biodiversity impacts.

In this respect, we propose that Nature Protection Benchmarks treat concerns or evidence of direct impacts on biodiversity, as well as upstream and downstream concerns on negative impacts of companies in the same manner. It is enough then for a company to be involved in at least one active biodiversity-related controversy which is unmitigated, for the portfolio’s exposure to be minimised over time with respect to this company or group of companies. In this way, the proposed benchmark overcomes the biodiversity accounting issue which cannot equate different impacts across different species or ecosystems at the level of different companies in the portfolio, and instead, it minimises its exposure to companies which negatively affect biodiversity from a value chain perspective, not just directly as per the previous Nature Impact Transition Benchmark.

### 3.1.3 Key Metric – EU (Sustainable) Nature Protection Benchmarks

Meanwhile, the Nature Protection Benchmarks (NPB) seek to minimise their exposure to biodiversity impacts across the value chain, proxied by the formula below.

$$\frac{\sum_{i=1}^{n} \begin{pmatrix} \textit{current value of investment in companies negatively affecting biodiversity} \\ \textit{directly or through value chain,} \\ \textit{without sufficient mitigation} \end{pmatrix}}{\textit{current value of all investments}}$$

*where n is the number of investee companies in the investments*

Benchmark administrators are advised to use the as a biodiverse sensitive areas the following list: Natura 2000 network of protected areas, UNESCO World Heritage sites and Key Biodiversity Areas (‘KBAs’), as well as other protected areas, as referred to in Appendix D of Annex II to Commission Delegated Regulation (EU) 2021/213957. Other areas which can be considered highly important to biodiversity include Alliance for Zero Extinction sites (AZEs), Important Bird and Biodiversity Areas (IBA), Important Plant Areas (IPA), International Union for Conservation of Nature (IUCN) protected areas designated as protected area management category IV, Ramsar sites that are not IUCN protected area management categories I-III, Buffer zones of UNESCO biosphere reserves, areas that include habitats of endangered species listed on the European Red List and / or the IUCN Red List as well as populations of species protected under Directive 92/43/EEC and Directive 2009/147/EC of the European Parliament and of the Council at a favourable conservation status; World Heritage Sites (WHS), areas on a State Party’s official Tentative List for WHS Inscription, the Habitats Directive (92/43/EEC) and the Birds Directive (2009/147/EC) or registered as a Protected Areas in the World Database of Protected Areas (WDPA) as well as ‘protected areas’ in the European Environment Agency’s Common Database on Designated Areas (CDDA) or areas of high biodiversity value outside protected areas’ (land with high biodiversity value as referred to in Article 7b(3) of Directive 98/70/EC of the European Parliament and of the Council).

On the other hand, concerns or unequivocal evidence of companies linked either with upstream suppliers or downstream uses of biodiversity policies can be assessed through fines or more generally regulatory interventions, derogations from biodiversity protection policies for specific economic activities of a firm, but also concerns of third parties which are not conflicted from a financial standpoint with the firm which negatively affect biodiversity. In this way, NGOs and other trusted $3^{rd}$ parties which raise concerns that are left unmitigated by particular companies can represent a valid source for classifying companies within a portfolio as negatively affecting biodiversity or not. Benchmark administrators may allow for a 6 month period for companies accused of wrongdoing in relation to biodiversity towards companies proving that their potential or current impact is mitigated against.

## 3.2 Pathways to portfolios with no negative impact to biodiversity-sensitive areas

To achieve the key objective under EU legislation as well as the Kunming-Montreal Global Biodiversity Framework of proper safe-guarding and resilience of ecosystems worldwide, we propose three different nature benchmarks, designed to minimise the exposure to economic activities with negative impacts on biodiversity-sensitive areas, taking into account the extent to which such impacts are effectively mitigated.

The final benchmark objective is to reach no exposure to economic activities with negative impacts on protected areas by 2050, from an initial diversified parent index. Thus, we propose three different types of benchmarks:

- A Nature Protection Benchmark and a Sustainable Nature Protection Benchmark, which from the inception year requires a 30% reduction in exposure to investable entities negatively impacting biodiversity both directly or through their supply chains and subsequently a 10% year-on-year reduction to this exposure. The difference in the two benchmarks is that the Sustainable Nature Protection Benchmark complies with ESMA’s fund naming rules fully by including the full PAB exclusions to be able to use the title sustainable.
- A Nature Impact Transition Benchmark, which only requires a 10% year-on-year reduction to economic activities negatively impacting biodiversity.

Where minimising exposure to economic activities with negative impacts on biodiversity takes into account mitigation if sufficient.

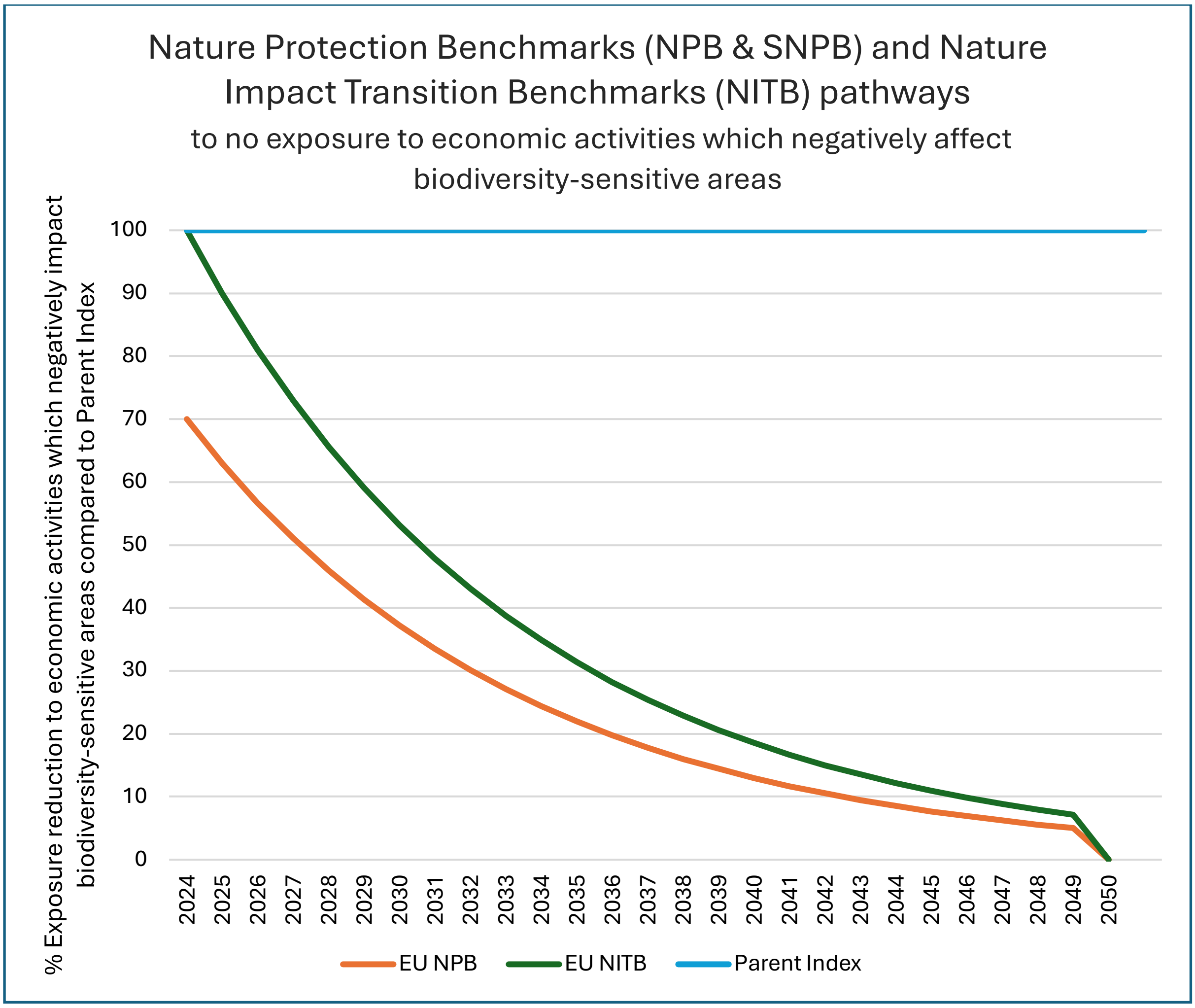

*Figure 1: Nature Protection Benchmarks and Nature Impact Transition Benchmarks pathways to no exposure to economic activities which negatively affect biodiversity-sensitive areas*

## 3.3 State of Data & Disclosures

### 3.3.1 An Expanding Data Foundation for Nature Benchmarks

For companies in the EU, the CSRD and ESRS E4 Biodiversity and Ecosystems will result in an increasing amount of data available on specific impact metrics such a list of material sites which are located in or near biodiversity-sensitive areas and whether activities related to these sites negatively affect these areas. In the next five years, more companies will need to publicly report information following the European disclosure standards if they identify this sustainability matter to be material for their activities (following the principle of double materiality). This should also lead to an increase in data required and obtained from their value chain.

In the meantime, companies which are responding to CDP are already disclosing information which allows for the quantification of the key metric underpinning Nature Benchmarks. In 2023, 1036 companies have reported over 2845 sites as being in or near biodiversity sensitive areas, together with their own assessment of whether negative impacts have been mitigated against and how that has been achieved.

The regions and countries whose companies are most represented in the CDP disclosure are EU, US and Canada, Japan, UK and Brazil. Among the economic sectors and their corresponding sites which are most represented include: manufacturing, infrastructure, materials as well as fossil fuels sites.

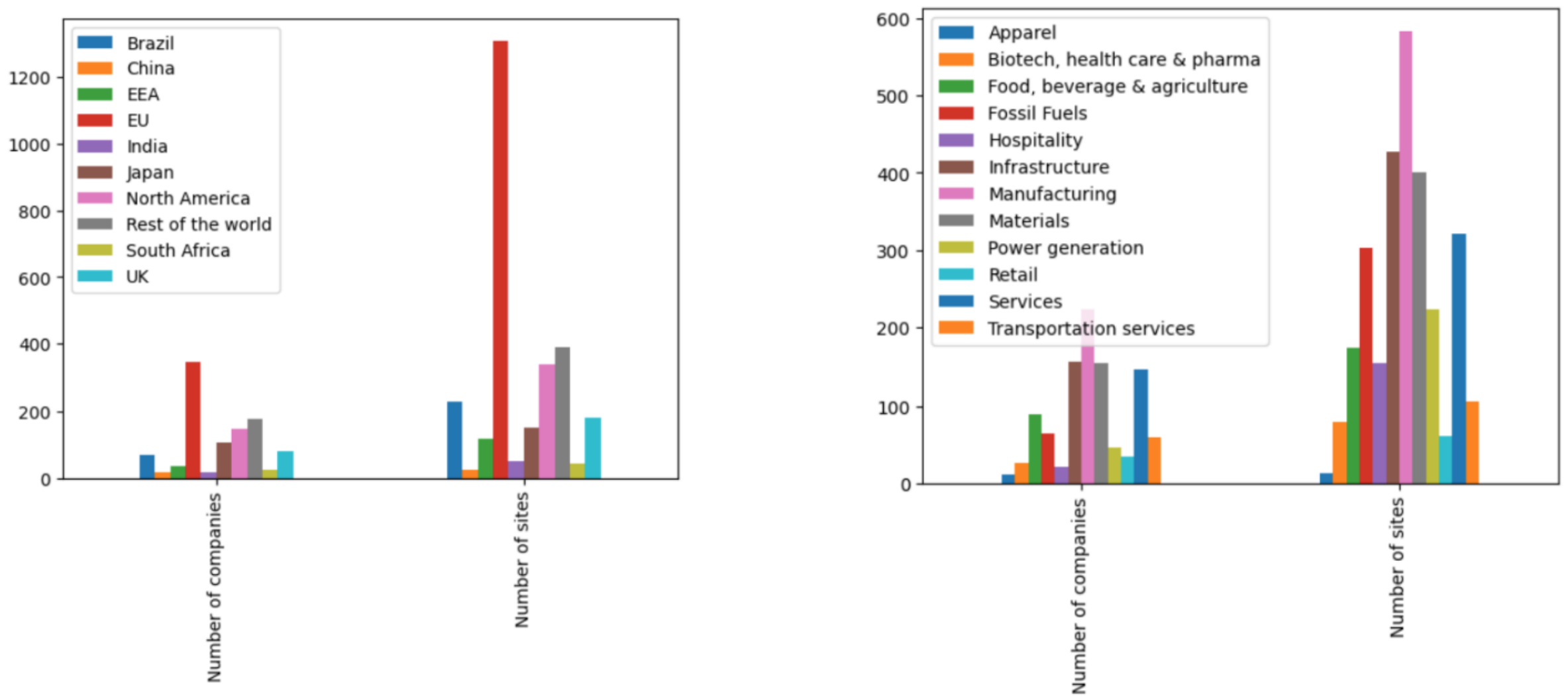

*Figure 2: Companies that disclosed sites/operations in biodiversity sensitive areas, per primary industry (CDP ACS), per HQ Region*

Out of the 2845 sites which companies report as negatively affecting biodiversity sensitive areas, operational and physical controls, together with product design are the most common reported mitigation activities. A high proportion also report restoration activities and site selection. Finally, over c.400 sites are also reported deploying biodiversity offsets which are the last step of the mitigation hierarchy towards minimising negative effects on biodiversity.

### 3.3.2 Lessons from the Measurement Literature

The academic literature uses a wide range of exposure measures — corporate footprints based on Mean Species Abundance, nature-dependence scores, text-based measures derived from annual reports, media attention indices, environmental incidents, land-use indicators and protected-area designations. These measures capture different objects: a footprint measures impact, a dependence score measures vulnerability, a media index measures attention and a protected-area designation measures policy. The same sign should not be expected across them, and no current measure fully isolates nature risk from climate and broader environmental exposure. The most widely used footprint measure relies partly on sector averages and incompletely captures soil, invasive-species, freshwater and marine effects (Garel et al., 2024), while text-based measures reflect managerial disclosure choices as well as underlying exposure (Bax & Ćehajić, 2026).

Three lessons follow for the Nature Benchmarks. First, liquid markets favour simple, verifiable measures: of 158 biodiversity metrics catalogued by the IFC, only 33 are used in bond issuance and 32 by fund managers (Sayn-Wittgenstein et al., 2025). A key metric based on the location of sites relative to biodiversity-sensitive areas and the presence of mitigation — consistent with SFDR PAI 7, ESRS E4 and CDP disclosure — is precisely the type of simple, verifiable measure that markets can price and administrators can replicate. Second, because markets already price direct impacts but not value-chain impacts (Duan et al., 2026), the data innovation encouraged from benchmark administrators should be concentrated on mapping upstream and downstream links, where the marginal value of information is highest. Third, the literature's warning that a single biodiversity score conceals whether prices respond to physical degradation, regulation, litigation or information supports our expectation that additional disclosure datapoints will, over time, allow administrators to differentiate within the part of the portfolio that negatively affects biodiversity-sensitive areas.

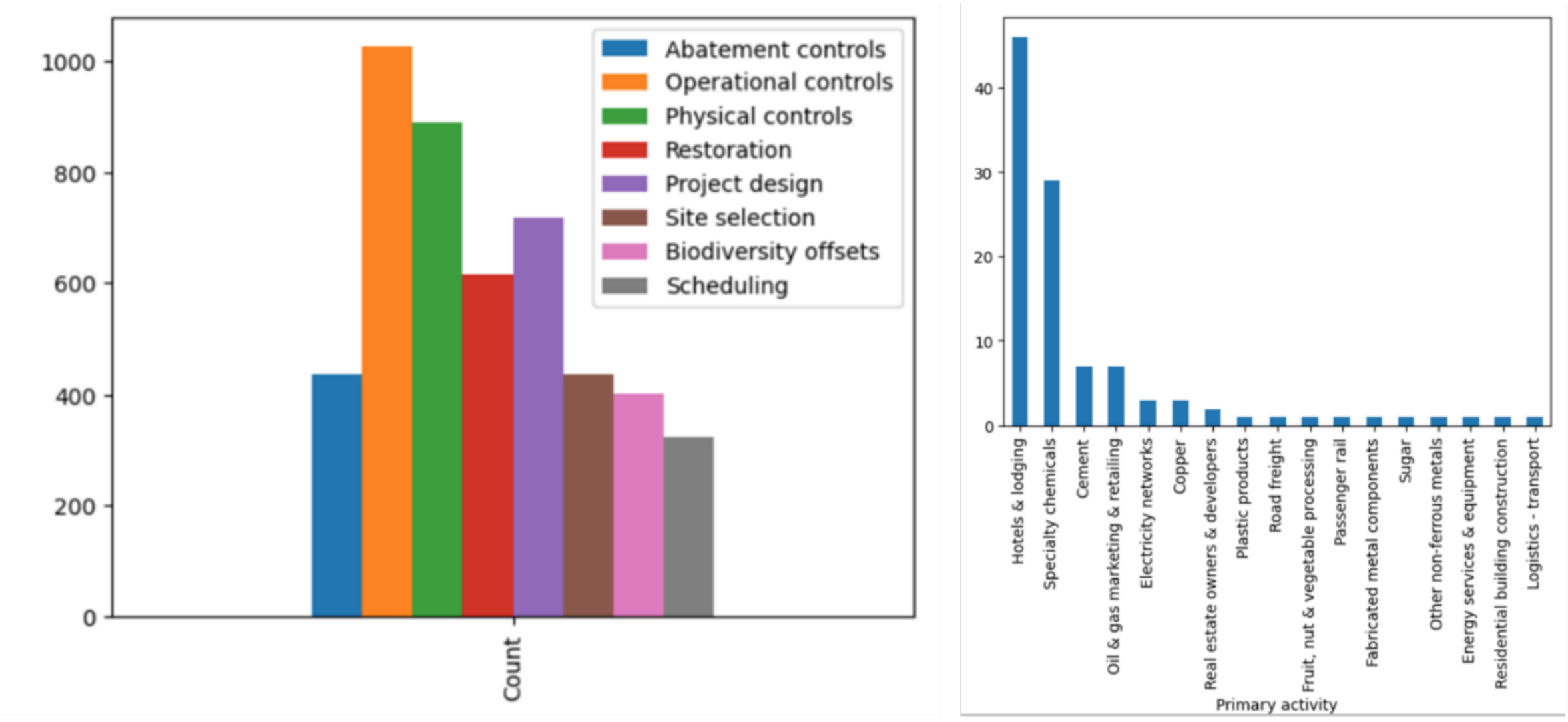

*Figure 3: Types and count of mitigation activities undertaken by sites which negatively affect biodiversity sensitive areas (left) and count of sites by economic sector which did not undertake mitigating actions among the 2845 sites. Source: CDP (2023)*

The Data Availability Annex to the July 2023 SFDR briefing of the EU Platform on Sustainable Finance (EU Platform on Sustainable Finance, 2023) further noted as follows with respect to biodiversity, "data vendors have the ability to map company location and biodiversity controversies to areas of biodiverse sensitivity and thus are able to provide better estimate coverage for PAI 7, as a result of bringing together different data sets”.

In this respect, the proposed benchmarks allow for both an extensive identification of biodiversity concerns, controversies and proven links between economic activities and negative impacts on protected areas, all the while allowing for data innovation from benchmarks administrators to illustrate this link, both directly as well as in the upstream and downstream supply chains.

## 3.4 Maintaining the Benchmarks

### 3.4.1 Remediation procedure

If a nature benchmark index misses its trajectory target in a given year, the following remediation procedure commences:

- In the year of the target miss, the benchmark administrator must explain the reason for the miss and list all the steps that will be taken to ensure that the adjusted target for next year (i.e., the target based on the original trajectory) is achieved.
- The index would lose its credibility accreditation should any of the following occur:
  - The targets are not achieved in a given year and the target miss is not compensated for in the following year; or
  - The targets are not achieved on three occasions in any consecutive 10-year period.

## 3.5 Minimum Requirement on Exclusions

### 3.5.1 Universe pre-filters

We recommend consideration of the potentially harmful implications of investing in securities which violate global standards such as, for instance, the UN Guiding Principles on Business and Human Rights (UNGP Principles). While some may consider such investments potentially marginal in size, they can be seen by others as setting an unfortunate precedent. Hence, the consideration of potentially harmful effects of investing in securities is recommended so as to lead by example and adhere to the UN's precautionary principle. As a result of these precautionary considerations, we suggest the following universe pre-filters. The approach adopted here is based on (EU) 2020/1818, Art 12.

1. Exclusion of controversial weapons: a consensus has emerged over the years around the exclusion of landmines and cluster bombs driven by conventions and UN principles. European countries are signatories of the Convention on Landmines and Cluster Munitions and the vast majority prohibit investments in controversial weapons.
2. Exclusion of companies being found in violations of global norms (namely UNGP, OECD Guidelines, and ILO Conventions in line with the minimum safeguards logic of the Taxonomy). We recommend exclusions of violators of global norms as investors are increasingly considering those companies as worst offenders and are excluding them from their ESG (including climate) investment strategies.
3. Exclusion of companies being found or estimated to be in significant violations of the EU’s six precautionary principle derived environmental objectives: 1) climate change mitigation; 2) climate change adaptation; 3) sustainable use and protection of water and marine resources; 4) transition to a circular economy, waste prevention and recycling; 5) pollution prevention and control; 6) protection and restoration of biodiversity and ecosystems.
4. Additional activity-related exclusions - for the Nature Protection Benchmark (NPB) and Sustainable Nature Protection Benchmark (SNPB), additional exclusions apply from 2035 to companies undertaking capital expenditure on new greenfield activities that directly convert natural habitats in biodiversity-sensitive areas and to companies without a deforestation policy or commitment to being deforestation-free. New activities that convert natural habitats are fundamentally inconsistent with the nature protection objective of these benchmarks. Deforestation is similarly incompatible with this objective, while the requirement also reflects the direction of EU regulation under the EU Deforestation Regulation (EUDR) (*Regulation (EU) 2023/1115*), which requires relevant commodities and products placed on or exported from the EU market to be deforestation-free. The 2035 application date provides a transition period for companies to align future capital expenditure decisions and deforestation practices with these requirements before the exclusions become binding for benchmark eligibility.

For further activity and reporting related exclusions see Table 1.

## 3.6 Review Process for Minimum Standards

A continuous review process is crucial to ensure that ambitions are aligned with technological and market developments, as well as the state of nature. The extent of biodiversity loss in the world is due to both economic activities as well as in the future to the changing climate itself.

We expect that the quality and quantity of available data and related power estimation possibilities will improve over the coming years.

Other disclosure frameworks and standards are emerging globally focusing on nature, including water-related impacts and dependencies. Those include the existing GRI, the TNFD that launched in 2024 its first batch of test companies implementing the framework.

We expect that the additional disclosure datapoints could help further design and differentiate within the part of the benchmark/portfolio which negatively affects biodiversity sensitive areas. For example, better datapoints on the extent of the areas affected could allow for benchmark administrators to optimise the weight of each company which is up for minimisation in the Nature Benchmark. The precautionary principle should be applied in all cases.

The three-yearly review should also draw on the evolving empirical evidence on the pricing of nature in financial markets. The current evidence base is concentrated in a short window after 2021 and cannot yet distinguish a durable risk premium from a period of rapid learning (Garel et al., 2024). We therefore recommend that each review assess, at a minimum, the following questions:

- whether the nature exposure captured by the key metric is additional to climate and broader environmental exposure, so that the benchmarks are not a restatement of the EU Climate Benchmarks;
- whether the reduction in benchmark exposure is accompanied by a measurable change in the cost of capital, credit terms or ownership of the affected companies — i.e. whether the quantity channel identified as missing in the lending evidence (Bax & Ćehajić, 2026) is being activated;
- whether progress in value-chain attribution (supply-chain mapping, EU Deforestation Regulation traceability, ESRS E4 value-chain reporting) allows the upstream and downstream component of the Nature Protection Benchmarks' key metric to be quantified rather than assessed through controversies alone (Duan et al., 2026);
- whether reallocation induced by the benchmarks is producing ecological improvement at the sites concerned, rather than merely shifting exposure across jurisdictions (Kaat & Raabe, 2026);
- whether the market infrastructure for nature-positive instruments — biodiversity credits, conservation bonds and nature-linked loans — has matured sufficiently in terms of price discovery, verification and additionality to warrant a positive allocation component in future iterations (Wunder et al., 2025; Sayn-Wittgenstein et al., 2025); and

- the distributional consequences of protected-area designation and conservation, which the literature shows can raise some asset values while reducing others and can accrue unequally (Ahlvik & Kooten, 2024; Lang et al., 2023), so that the benchmarks' contribution to a just transition can be assessed.

# 4 Practical Implementation Testing

As a proof of concept, we carried out practical implementation testing with one of Europe’s largest sustainability-focused asset managers to identify potential shortcomings in the proposed benchmark design and assess the feasibility in practice. The results of the implementation testing were presented at an asset manager event in November 2025.

The implementation exercise indicated that asset managers may seek to use different data providers, reflecting existing data contracts and data pipelines. This highlighted the need either for an open-source data arrangement or for sufficient flexibility in the selection of data sources, including proprietary data. Such flexibility may be necessary to support broad adoption of the Nature Protection Benchmarks across different market participants.

An open-source solution could support consistency in how the intended benchmark exposures are implemented by reducing differences arising solely from the choice of data provider. The challenges associated with the use of different ESG data providers are well documented. Berg et al. (2022) demonstrated substantial divergence in ESG ratings across providers. In the absence of a common data source, differences in the underlying data could therefore weaken consistency in the implementation of Nature Protection Benchmarks and their intended exposure profiles. At the same time, market participants may have different considerations when selecting an appropriate data source, including existing data infrastructure, coverage and methodological preferences. Requiring a single open-source dataset could therefore itself constrain market adoption. Thus, the benchmark framework should consequently balance comparability and consistency of implementation with sufficient flexibility in the choice of data sources.

# 5 Conclusion

This brief proposes a framework for incorporating nature protection into mainstream investment benchmarks by building on the established architecture of the EU Climate Benchmarks. The three proposed voluntary Nature Protecting Benchmarks provide different levels of ambition while sharing a common objective: progressively reducing investment exposure to economic activities that negatively affect biodiversity-sensitive areas without sufficient mitigation. In doing so, they translate nature-protection objectives into transparent and progressively more ambitious portfolio construction requirements, with measurable year-on-year improvements providing clear evidence of progress towards nature-protection objectives.

The proposed benchmarks use nature-related information already available to investors, while recognising current limitations in nature measurement and disclosure. They focus on measurable negative impacts and are designed to evolve as data and methodologies improve. The proposed review process provides a mechanism for strengthening the minimum standards over time, including through greater consideration of value-chain impacts and activities that contribute positively to the protection and restoration of biodiversity and ecosystems.

For policymakers, the proposed benchmarks provide a means of translating nature-protection objectives into a common market signal and, through benchmark construction, into investment decisions. The evidence reviewed in this brief shows that policy and information signals can make nature-related impacts financially relevant and that institutional investors are already reallocating capital in response to biodiversity risk, but without a common standard to guide that reallocation. Common minimum standards can help direct this response towards companies that mitigate their negative impacts, while the year-on-year reduction pathway provides a systematic mechanism for progressively reducing portfolio exposure to unmitigated harm.

The proposed minimum standards therefore provide a basis for further policy and market consultation, and refinement towards a common voluntary framework for Nature Protecting Benchmarks. Building on the precedent of the EU Climate Benchmarks would allow policymakers to establish comparable benchmark products, while preserving flexibility for investors and benchmark administrators in how those minimum requirements are implemented and complemented.